\documentclass[11pt]{article}
\usepackage[a4paper,margin=25mm]{geometry}
\usepackage[T1]{fontenc}
\usepackage{lmodern}
\usepackage{amsmath,amssymb,amsthm,mathtools}
\usepackage{booktabs,enumitem,microtype,xcolor}
\usepackage[colorlinks=true,linkcolor=blue!45!black,citecolor=blue!45!black,urlcolor=blue!45!black]{hyperref}
\usepackage{fancyhdr}
\newtheorem{theorem}{Theorem}
\newtheorem{lemma}{Lemma}[section]

\newtheorem{corollary}[theorem]{Corollary}
\theoremstyle{definition}
\newtheorem{definition}{Definition}

\numberwithin{equation}{section}
\newcommand{\GCC}{\operatorname{GCC}}
\newcommand{\comp}{\operatorname{comp}}
\newcommand{\dist}{\operatorname{dist}}
\newcommand{\PMC}{\mathrm{PMC}}
\newcommand{\MM}{\mathrm{MM}^{*}}
\newcommand{\Nzero}{n_0(k,r)}

\title{Good-Neighbor Component Diagnosability of High-Dimensional Hypercubes}
\author{Yuxin Zhang$^1$,
Rong-Xia Hao$^{1,}$\footnote{Corresponding author.
\newline\indent{E-mail: {\tt 25121507@bjtu.edu.cn} (Y.\ Zhang),
{\tt rxhao@bjtu.edu.cn} (R.-X.\ Hao),
{\tt 24110498@bjtu.edu.cn} (A.\ Ma),
{\tt hsiehsy@mail.ncku.edu.tw} (S.-Y.\ Hsieh),
{\tt spade@ntub.edu.tw} (J.-M.\ Chang)}
}\ ,\ 
Ansong Ma$^1$,
Sun-Yuan Hsieh$^{2}$, 
Jou-Ming Chang$^{3,*}$ \\ \\
{\small $^1$School of Mathematics and Statistics, Beijing Jiaotong University, Beijing 100044, China}\\
{\small $^2$Department of Computer Science and Information Engineering, National Cheng Kung University,} \\ {\small Tainan 701, Taiwan} \\
{\small $^3$Institute of Information and Decision Sciences, National Taipei University of Business,} \\ {\small Taipei 10051, Taiwan}}
\date{}

\begin{document}
\maketitle

\begin{abstract}
Fault diagnosis is crucial for the reliable operation of multiprocessor systems. This paper investigates a form of hybrid diagnosability in hypercubes $Q_n$. For a connected graph $G$, a subset $F\subseteq V(G)$ is a $k$-good-neighbor $r$-component cut if $G-F$ has at least $r\ge 2$ components, and each component has minimum degree at least $k$. Denote by $\GCC_{k,r}(G)$ the minimum cardinality among all $k$-good-neighbor $r$-component cuts of $G$. The $k$-good-neighbor $r$-component diagnosability, denoted by $D_{k,r}^{\mathcal M}(G)$, is the maximum size of a $k$-good-neighbor $r$-component fault set that the system can reliably identify, where $\mathcal M$ belongs to two diagnostic models, $\PMC$ and $\MM$. In this paper, we extend the value $D_{2,2}(Q_n)=8n-21$ obtained by Mao et al.~(2026) to arbitrary integers $k\ge2$ and $r\ge2$, subject to an explicit sufficient dimension condition. Put
$n_0(k,r)=2^{k-1}[r^2(2^k-1)+2r(1-k)+2]$. For every $n\ge n_0(k,r)$, under both the PMC and MM$^*$ models, we obtain that 
\[
 D_{k,r}^{\mathcal M}(Q_n)=2^k\left[r(n-k)-\binom{r+1}{2}+2\right]-1.
\]
As a by-product, we determine $\GCC_{k,r+1}(Q_n)$ and establish
$D_{k,r}^{\mathcal M}(Q_n)=\GCC_{k,r+1}(Q_n)+2^k-1$ in the same range.
\end{abstract}

\section{Introduction}

The hypercube $Q_n$ has vertex set $\{0,1\}^n$, with two vertices adjacent if they differ in exactly one coordinate. Alternatively, hypercubes can be defined recursively via the Cartesian product, i.e., $Q_n=Q_{n-k}\mathbin\square Q_k$ for any $k$ with $1\leq k\leq n-1$, and $Q_1 = K_2$ is the complete graph on two vertices. For a graph $G$ and $X\subseteq V(G)$, let $G[X]$ denote the subgraph of $G$ induced by $X$, and write $N_G(X)=\{v\in V(G)\setminus X: v\text{ has a neighbor in }X\}$ and $N_G[X]=X\cup N_G(X)$. The sets $N_G(X)$ and $N_G[X]$ are called the \emph{open neighborhood} and \emph{closed neighborhood} of $X$, respectively. We omit the subscript when the graph $G$ is clear from the context. For a vertex subset $F\subseteq V(G)$, $G-F$ denotes the graph obtained from $G$ by removing $F$. Let $\comp(H)$ denote the number of connected components of a nonempty graph $H$, and let $\delta(H)$ denote the minimum degree of vertices in $H$.

\begin{definition}
A set $F\subseteq V(G)$ is a \emph{$k$-good-neighbor $r$-component fault set} if
\begin{equation}\label{eq:admissible}
 \delta(G-F)\ge k,\qquad \comp(G-F)\ge r.
\end{equation}
For $r\ge 2$, a vertex set $F$ satisfying \eqref{eq:admissible} is called a
\emph{$k$-good-neighbor $r$-component cut} of $G$. The
\emph{$k$-good-neighbor $r$-component connectivity} of $G$, denoted by
$\GCC_{k,r}(G)$, is the minimum size of such a cut, provided that one exists.
\end{definition}

In a computing system, the collection of all test results used to detect failures is called the \emph{syndrome}. In the PMC model, a fault-free tester reports 0 if the tested neighbor is
fault-free and 1 if it is faulty. In the MM$^*$ model, a fault-free comparator
compares every unordered pair of distinct neighbors and reports 0 if both are
fault-free and 1 otherwise. A faulty tester or comparator may report either
outcome. A group of failing processors is called a \emph{faulty set}, denoted as $F$. Given a syndrome $\sigma$, we say that $F$ is \emph{consistent with} $\sigma$ if $F$ can produce $\sigma$. If faulty testing vertices are present, the testing results may be unreliable. As a result, a specific faulty set $F$ may be consistent with multiple syndromes. Conversely, different faulty sets can yield the same syndrome. Therefore, accurately identifying the faulty set that generates the observed syndrome is essential. We define $\sigma(F)=\{\sigma\colon\, F\ \text{is consistent with}\ \sigma\}$. Two distinct faulty sets $F_1$ and $F_2$ are said to be \emph{indistinguishable} if they are consistent with the same syndrome $\sigma$, i.e., $\sigma(F_1)\cap\sigma(F_2)\ne\emptyset$. Otherwise, $F_1$ and $F_2$ are \emph{distinguishable}.

Currently, two well-known diagnostic models are available for distinguishing between fault sets, thereby facilitating assessment of these systems' diagnostic capability under these models, which are the PMC model~\cite{Chang2020, Lin2018, PMC1967} and the MM* model~\cite{Hsieh2008, MM*1981}.

\begin{definition}\label{def:diagnosability}
For $\mathcal M\in\{\PMC,\MM\}$, a graph $G$ is \emph{$k$-good-neighbor $r$-component $t$-diagnosable} if every two distinct $k$-good-neighbor $r$-component fault sets
$F_1,F_2\subseteq V(G)$ with $|F_1|,|F_2|\le t$ are distinguishable under $\mathcal M$. The \emph{$k$-good-neighbor $r$-component diagnosability} of $G$, denoted by $D_{k,r}^{\mathcal M}(G)$, is the largest integer $t$ for which $G$ is $k$-good-neighbor $r$-component $t$-diagnosable.
\end{definition}

Building on the definition above, several studies on the $k$-good-neighbor $r$-component diagnosability have recently appeared. For hypercubes, Mao et al.~\cite{Mao2026} proved that $D_{2,2}^{\mathcal M}(Q_n)=8n-21$ for $n\ge24$ in both models $\mathcal M$. For bubble-sort networks $B_n$, Liao et al.~\cite{Liao2026} proved that $D_{2,2}^{\PMC}(B_n)=8n-29$ for $n\ge25$. For star networks $S_n$, Meng et al.~\cite{Meng2027} proved that $D_{2,2}^{\mathcal M}(S_n)=12n-37$ for $n\ge18$ and $D_{2,3}^{\mathcal M}(S_n)=18n-61$ for $n\ge27$ in both models $\mathcal M$. Zheng et al.~\cite{Zheng2026} provided a sufficient condition for the $k$-good-neighbor $2$-component diagnosability of general graphs $G$ in both diagnostic models, based on the $g$-restricted connectivity $\kappa^g(G)$. In this paper, we extend the result of \cite{Mao2026} to the $k$-good-neighbor $r$-component diagnosability of hypercubes for arbitrary $k,r\ge2$ and sufficiently large $n$.

For the rest of this paper, unless explicitly stated otherwise, let
\begin{equation}\label{eq:parameters}
 k\ge2,\quad r\ge2,\quad h=2^k,\quad M=rh,
 \quad b=b_{k,r}(n)=h\left[r(n-k)-\binom{r+1}{2}+1\right],
\end{equation}
and define
\begin{equation}\label{eq:nzero}
\Nzero=\frac h2\bigl[r^2(h-1)+2r(1-k)+2\bigr].
\end{equation}

In this paper, we present the following main result.

\begin{theorem}\label{thm:main}
For all integers $k,r\ge2$ and $n\ge\Nzero$,
\begin{equation}\label{eq:main}
 D_{k,r}^{\PMC}(Q_n)=D_{k,r}^{\MM}(Q_n)
 =2^k\left[r(n-k)-\binom{r+1}{2}+2\right]-1.
\end{equation}
Furthermore, in the same range,
\begin{equation}\label{eq:connectivity}
\GCC_{k,r+1}(Q_n)
 =2^k\left[r(n-k)-\binom{r+1}{2}+1\right].
\end{equation}
Consequently,
$D_{k,r}^{\PMC}(Q_n)=D_{k,r}^{\MM}(Q_n)=\GCC_{k,r+1}(Q_n)+2^k-1$.
\end{theorem}

\bigskip
\section{Preliminaries}

To simplify the diagnostic conditions in both diagnostic models, this section first establishes an equivalent criterion for indistinguishability with respect to two distinct fault sets. The reduction holds for general graphs.

\begin{figure}[h]
\begin{center}
\includegraphics[width=0.85\textwidth]{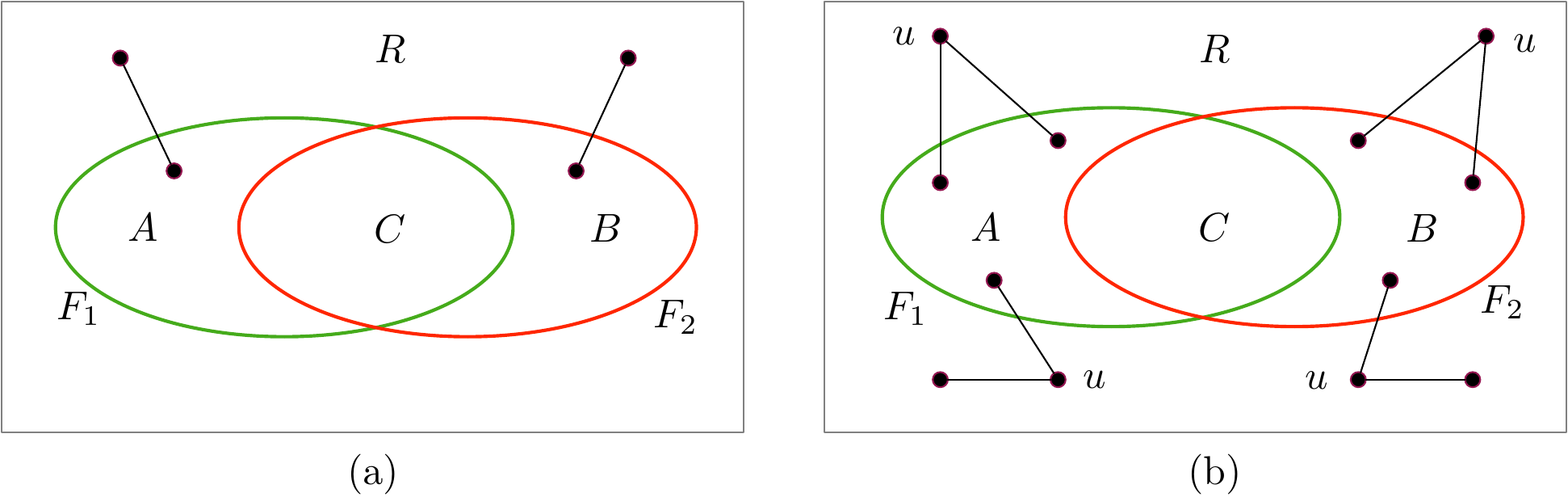}
\caption{Distinguishability of fault sets under diagnostic models: (a) PMC; (b) MM$^*$.}
\label{fig:distinguishability}
\end{center}
\end{figure}

For disjoint subsets $U_1, U_2\subseteq V(G)$, let $E_G(U_1,U_2)$ denote
the set of edges with one endpoint in each set. For two fault sets $F_1,F_2$,
we use the following partition of $V(G)$.
\begin{equation}\label{eq:partition}
 C=F_1\cap F_2,\quad A=F_1\setminus F_2,\quad
 B=F_2\setminus F_1,\quad R=V(G)\setminus(F_1\cup F_2).
\end{equation}
In the PMC model, the standard distinguishability criterion is the existence
of an edge joining $R$ to $A\cup B$, as shown in Fig.~\ref{fig:distinguishability}(a) (see~\cite{Dahbura1984}).
In the MM$^*$ model, distinguishability is equivalent to the existence of
a vertex $u\in R$ having two neighbors in $A$, or two neighbors in $B$, or
one neighbor in $R$ and one in $A\cup B$, as shown in Fig.~\ref{fig:distinguishability}(b) (see~\cite{Sengupta1992}).

\medskip

\begin{lemma}\label{lem:models}
Suppose $\delta(G-F_i)\ge2$ for $i=1,2$. Then $F_1,F_2$ are
indistinguishable under either model if and only if
\begin{equation}\label{eq:noedges}
 E_G(R,A\cup B)=\varnothing.
\end{equation}
If $\delta(G-F_i)\ge k$ for $i=1,2$ and $k\ge2$, each nonempty one of
$G[A],G[B],G[R]$ has minimum degree at least $k$ whenever
\eqref{eq:noedges} holds.
\end{lemma}

\begin{proof}
Only the MM$^*$ implication from indistinguishability to
\eqref{eq:noedges} requires proof. Suppose $u\in R$ has a neighbor in
$A$. Indistinguishability implies that $u$ has at most one neighbor in
$A$ and no neighbors in $R$. Thus, in $G-F_2=G[A\cup R]$, $u$ has
degree at most one, contradicting $\delta(G-F_2)\ge2$.
Interchanging $A$ and $B$
excludes edges from $R$ to $B$. Conversely, \eqref{eq:noedges} excludes
every listed distinguishing configuration in either model.

Under \eqref{eq:noedges}, every vertex of $A$ has all its neighbors in $G-F_2$ within $A$, and every vertex of $B$ has all its neighbors in $G-F_1$ within $B$. Additionally, every vertex of $R$ has all its surviving neighbors in $R$.
The asserted minimum-degree bounds follow.
\end{proof}

The following lemma provides a lower bound on the number of vertices in terms of the minimum degree of a subgraph.

\medskip
\begin{lemma}\label{lem:minsize}
If $X\subseteq V(Q_n)$ is a nonempty set and $\delta(Q_n[X])\ge k$, then
$|X|\ge2^k$. Equality holds only when $X$ is a $k$-dimensional subcube.
\end{lemma}

\begin{proof}
The proof proceeds by induction on $k$. For $k=0$, the assertion and its equality case are immediate.
For $k\ge1$, $X$ contains an edge, so it connects both sides of some
coordinate split of $Q_n$. Let the two nonempty sections of $X$ be $X_0$ and $X_1$.
Each vertex has at most one neighbor across this split, so each induced
section has minimum degree at least $k-1$. By induction, $|X_i|\ge2^{k-1}$,
and hence $|X|\ge2^k$.

If equality holds, both $X_0$ and $X_1$ are $(k-1)$-subcubes. Every vertex in
each section has exactly $k-1$ internal neighbors, so it must have its
unique mate across the split in the other section. Hence, their projections
are identical, and their union is a $k$-subcube.
\end{proof}

The following result bounds the total number of surviving vertices outside
one large component of $Q_n-S$.

\begin{lemma}[See~\cite{Zhou2017}]
\label{lem:giant}
Let $n\ge5$ and $0\le q\le n-3$. If $S\subseteq V(Q_n)$ satisfies
\begin{equation}\label{eq:giantthreshold}
 |S|\le n(q+1)-\frac{q(q+3)}2-1,
\end{equation}
then $Q_n-S$ has a component $L$ with
\begin{equation}\label{eq:giantsize}
 |V(L)|\ge2^n-|S|-q.
\end{equation}
Equivalently, all components other than $L$ have at most $q$ vertices
\emph{in total}.
\end{lemma}

\bigskip
\section{A boundary estimate for across subcube neighborhoods}

For integers $d\ge0$ and $s\ge1$, define
\begin{equation}\label{eq:phi}
 \phi_d(s)=ds-\binom{s+1}{2}+1.
\end{equation}

The following lemma gives an elementary vertex-boundary inequality.

\begin{lemma}\label{lem:ordinaryboundary}
Every nonempty $X\subseteq V(Q_d)$ with $|X|=s$ satisfies
$|N_{Q_d}(X)|\ge\phi_d(s)$.
\end{lemma}

\begin{proof}
We proceed by induction on $d$. If $d=0$, the nonempty set $X$ consists of
the only vertex of $Q_0$, so $s=1$ and
$|N_{Q_0}(X)|=\phi_0(1)=-\binom{2}{2}+1=0$.
If $X$ lies on one side of a coordinate split,
its external neighborhood consists of its neighborhood on that side
and $s$ distinct mates on the other side.
The induction hypothesis gives $\phi_{d-1}(s)+s=\phi_d(s)$.

Otherwise, let the two section sizes be $a,b\ge1$ with $a+b=s$.
The neighborhoods on the two sides are disjoint subsets of the
full external neighborhood. Thus

\begin{align*}
 |N_{Q_d}(X)|
 &\ge\phi_{d-1}(a)+\phi_{d-1}(b)\\
 &=\Big(\phi_{d}(a)-a\Big)+\Big(\phi_{d}(b)-b\Big) \\
 &=\left[(d-1)a-\binom{a+1}{2}+1\right]+\left[(d-1)b-\binom{b+1}{2}+1\right]\\
 &=(d-1)(a+b)-\left[{a+1 \choose 2}+{b+1 \choose 2}\right]+2\\
 &=(d-1)s-\left[{s+1 \choose 2}-ab\right]+2\\
 &=\phi_{d-1}(s)+ab+1\\
 &=\phi_d(s)+(a-1)(b-1)\ge\phi_d(s).
\end{align*}
\end{proof}

Note that the bound in the lemma above holds even when the right-hand side is nonpositive. In addition, no assumptions about the connectedness or independence of $X$ are required.

A \emph{$k$-dimensional subcube} is obtained by fixing $n-k$ coordinates
and allowing the other $k$ coordinates to vary. These $k$ coordinates
are its \emph{free coordinate set}. For two disjoint subgraphs $X, Y$ of $Q_n$, we denote $\dist(X, Y)$ to mean the \emph{distance} between $X$ and $Y$, i.e., the length of a shortest path from $X$ to $Y$ in $Q_n$. Particularly, if $X=\{x\}$, write $\dist(x, Y)$ instead of $\dist(\{x\}, Y)$.

\medskip
\begin{lemma}\label{lem:pair}
Let $U,V$ be disjoint $k$-subcubes of $Q_n$, with free coordinate sets
$I,J$. Let $t=|I\cap J|$, $p=k-t$, and $d=\dist(U,V)$. Then $d\ge1$ and
\begin{equation}\label{eq:pairformula}
 |N[U]\cap N[V]|=
 \begin{cases}
  (p+1)2^{t+1},&d=1,\\
  2^{t+1},&d=2,\\
  0,&d\ge3.
 \end{cases}
\end{equation}
In particular, if $I\ne J$ and $U$ and $V$ are nonadjacent,
then $|N[U]\cap N[V]|\le2^k$; without the nonadjacency assumption,
$|N[U]\cap N[V]|\le2^{k+1}$.
\end{lemma}

\begin{proof}
The distance $d=\dist(U, V)$ is the number of coordinates outside $I\cup J$ in which the two fixed patterns differ. Since $|I| = |J| = k$, we have $|I \setminus J| = |J \setminus I| = p$ and $|I\cup J|=2k-t$. Recall that $N[U]$ denotes the closed neighborhood of $U$, so $x\in N[U]\cap N[V]\Longleftrightarrow \dist(x,U)\le 1$ and $\dist(x, V )\le 1$. Here $\dist(x, U)$ means the number of coordinates fixed by $U$ at which $x$ differs. The free coordinates do not contribute to this distance. If $d\ge3$, no vertex can be within distance 1 of both subcubes, implying $N[U]\cap N[V]=\varnothing$.

For $d=2$, a common closed-neighborhood vertex $x\in N[U]\cap N[V]$ must agree with one pattern in all but one coordinate and with the other pattern in all but one coordinate. In this case, there are two choices. Additionally, all coordinates in $I\setminus J$ and $J\setminus I$ must match the fixed pattern on the opposite subcube, and the coordinates in $I\cap J$ form an independent subgraph of size $2^t$. As a result, this configuration yields $2\cdot 2^t=2^{t+1}$ vertices. (See Fig.~\ref{fig:Lemma 3.2}(a).)

For $d=1$, there is exactly one coordinate $a\notin I\cup J$ at which the fixed values of $U$ and
$V$ differ. Without loss of generality, assume that $U$ takes the value 0 and $V$ takes the value 1 at coordinate $a$. At every other coordinate outside $I\cup J$, their fixed values agree. Let $x\in N[U]\cap N[V]$. We count such vertices according to $x_a$ (i.e., the value in coordinate $a$).

\begin{figure}[h]
\begin{center}
\includegraphics[width=0.8\textwidth]{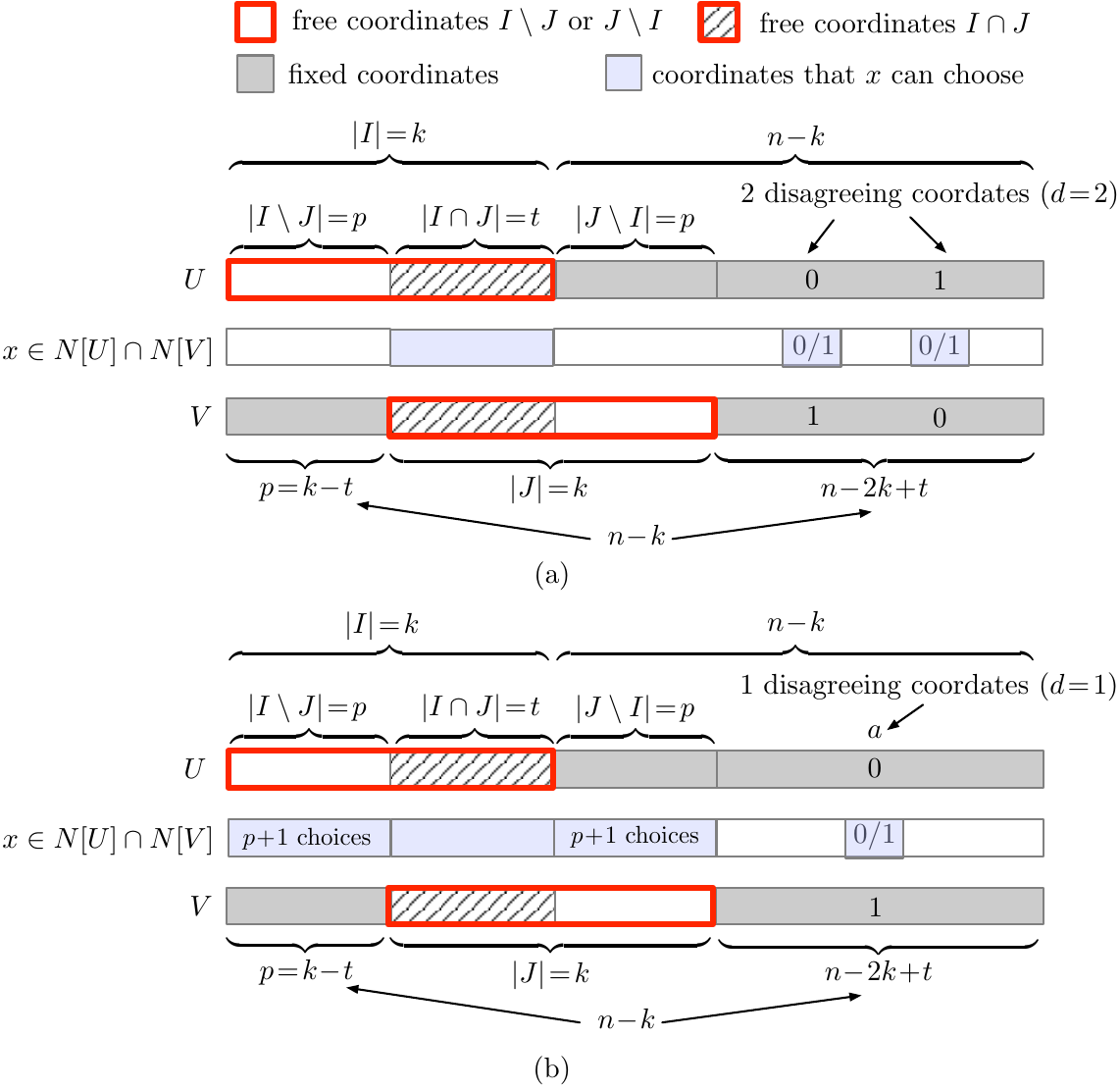}
\caption{Illustration of Lemma~\ref{lem:pair}: (a) $d=2$; (b) $d=1$.}
\label{fig:Lemma 3.2}
\end{center}
\end{figure}

For $x_a=0$, $x$ agrees with $U$ at coordinate $a$ and disagrees with $V$ there. Since $\dist(x, V)\le 1$, this is the only coordinate fixed by $V$ where $x$ can disagree with $V$. Consequently, $x$ must agree with $V$ at every coordinate in $I\setminus J$ and at every coordinate outside $I\cup J$ except $a$. All these coordinates are therefore determined. For coordinates in $J\setminus I$, these coordinates are free in $V$, so their values do not affect $\dist(x, V)$. However, they are fixed in $U$. Moreover, $x$ already agrees with $U$ at every coordinate outside $I\cup J$. Hence $\dist(x, U)$ is exactly the number of coordinates in $J\setminus I$ where $x$ differs from the fixed values of $U$. Since $|J \setminus I| = p$, the condition $\dist(x,U)\le 1$ allows precisely the following choices:
\begin{itemize}
\item $x$ agrees with $U$ at all $p$ coordinates, giving one choice;
\item $x$ differs from $U$ at exactly one of these coordinates, giving $p$ choices
\end{itemize}
From the choices above, since each coordinate is binary, choosing the differing coordinate determines its value. Thus, there are exactly $p + 1$ choices on $J\setminus I$. As $x\in N[U]\cap N[V]$, the first choice yields $x\in U$, so $\dist(x,U) = 0$, whereas $\dist(x,V) = 1$. Finally, the $t$ coordinates in $I\cap J$ are free in both subcubes. Their values can be chosen independently and do not affect either distance. Therefore, this case contributes exactly $(p + 1)2^t$ vertices.

For $x_a=1$, $x$ agrees with $V$ at coordinate $a$ but disagrees with $U$ there. The condition $\dist(x, U)\le 1$ forces $x$ to agree with $U$ at every other coordinate fixed by $U$. In particular, all coordinates in $J\setminus I$ are determined, as are those outside $I\cup J$. For the $p$ coordinates in $I\setminus J$, $x$ may either agree with $V$ everywhere or differ from $V$ at exactly one coordinate, yielding $p+1$ choices. The coordinates in $I\cap J$ again yield $2^t$ independent choices. Hence, this case also contributes exactly $(p+1)2^t$ vertices.

The two cases are disjoint because they differ at coordinate $a$, and they cover every vertex in $N[U]\cap N[V]$. Therefore, $|N[U]\cap N[V]|=2(p+1)2^t=(p+1)2^{t+1}$.  (See Fig.~\ref{fig:Lemma 3.2}(b).)

If $I\ne J$, then $p\ge 1$ and $t\le k-1$. For $d\ge 2$, the bound $2^{t+1}\le 2^k$ follows. For $d=1$, since $p+1\leq 2^p$, it follows that $(p + 1)2^{t+1}\le 2^{p+t+1}=2^{k+1}$.
\end{proof}

\medskip
\begin{lemma}\label{lem:cubefamily}
Let $U_1,\ldots,U_r$ be pairwise vertex-disjoint $k$-subcubes of $Q_n$.
Suppose that at most one unordered pair of subcubes has an edge between
its members. Then
\begin{equation}\label{eq:cubefamily}
 \left|N\!\left(\bigcup_{i=1}^r U_i\right)\right|
 \ge h\left[r(n-k)-\binom{r+1}{2}+1\right].
\end{equation}
\end{lemma}

\begin{proof}
Partition these subcubes into $\ell$ classes according to their free
coordinate sets. Let class $j$ contain $s_j$ subcubes, so
$s_1+\cdots+s_\ell=r$. Let $W_j$ be the union of the subcubes
in class $j$, and define $K_j=N[W_j]$.
After reordering the coordinates, we write
$W_j=\{0,1\}^k\times P_j$ for some set
$P_j\subseteq V(Q_{n-k})$ of size $s_j$.
Hence, $|N[W_j]|=|W_j|+|N(W_j)|=2^k\bigl(s_j+|N_{Q_{n-k}}(P_j)|\bigr)$.
Since we set $h=2^k$ in Eq.~\eqref{eq:parameters},
by Lemma~\ref{lem:ordinaryboundary} and Eq.~\eqref{eq:phi}, we obtain
\begin{equation}\label{eq:classbound}
|K_j|=|N[W_j]|
\ge h\bigl(s_j+\phi_{n-k}(s_j)\bigr)
=h\left[(n-k+1)s_j-\binom{s_j+1}{2}+1\right].
\end{equation}

We now analyze intersections of closed neighborhoods across different classes.
By Lemma~\ref{lem:pair}, a nonadjacent pair of subcubes contributes
at most $h=2^k$ to the intersection of their closed neighborhoods.
In contrast, an adjacent pair of subcubes has distinct free
coordinate sets, so its contribution is at most $2h=2^{k+1}$.
Let $\varepsilon=1$ in the latter case and $\varepsilon=0$ otherwise.
Applying the union bound to each intersection of two classes yields
\begin{equation}\label{eq:crossbound}
 \sum_{1\le a<b\le\ell}|K_a\cap K_b|
 \le h\sum_{1\le a<b\le\ell}s_as_b+\varepsilon h.
\end{equation}
If $\varepsilon=1$, then $\ell\ge2$. In all cases, we have
$\ell-\varepsilon\ge1$.

Let $W=\bigcup_{i=1}^rU_i$. Then $|W|=rh$ and $N[W]=\bigcup_{j=1}^\ell K_j$. By Eqs~\eqref{eq:classbound} and \eqref{eq:crossbound},
the first two terms of inclusion--exclusion give
\begin{align*}
 |N(W)|
 &= |N[W]|-|W|=|\bigcup_{j=1}^\ell K_j|-rh\\
 &\ge\left[\sum_{j=1}^\ell|K_j|-\sum_{1\le a<b\le\ell}|K_a\cap K_b|\right]-rh\\
 &\ge h\left[r(n-k)-\sum_{j=1}^\ell\binom{s_j+1}{2}
              -\sum_{1\le a<b\le\ell}s_as_b+\ell-\varepsilon\right]\\
 &=h\left[r(n-k)-\binom{r+1}{2}+\ell-\varepsilon\right]\\
 &\ge h\left[r(n-k)-\binom{r+1}{2}+1\right].
\end{align*}
\end{proof}


\section{The upper bound for diagnosability and connectivity}

In this section, we construct a pair of explicit indistinguishable fault sets to establish an upper bound on $D_{k,r}^{\mathcal M}(G)$ for $\mathcal M\in\{\PMC,\MM\}$. In the following proposition, for convenience, we call a sequence of coordinates a \emph{vector} and a \emph{unit vector} if it contains a sole ``1''.

\begin{lemma}\label{lem:upper}
If $m=n-k\ge\max\{r,3\}$, then in both diagnostic models
\[
 D_{k,r}(Q_n)\le b+h-1,
 \qquad \GCC_{k,r+1}(Q_n)\le b.
\]
\end{lemma}

\begin{proof}
Identify $Q_n$ with $Q_k\mathbin\square Q_m$. Let
$e_1,\ldots,e_r$ be distinct unit vectors of $\{0,1\}^m$, and put
\[
 P=\{e_1,\ldots,e_r\},\quad
 U_i=\{0,1\}^k\times\{e_i\},\quad
 W=\bigcup_{i=1}^rU_i.
\]
The subcubes $U_i$ are pairwise nonadjacent. Define
\begin{equation}\label{eq:upperpair}
 F_1=N(W)=\{0,1\}^k\times N_{Q_m}(P),\qquad F_2=F_1\cup U_1.
\end{equation}
The set $N_{Q_m}(P)$ consists of the zero vector, the sum of two vectors from $P$, and weight-two vectors in which one nonzero entry matches a unit vector from $P$ and the other is chosen at a coordinate that differs from those of $P$. Hence,
\begin{align}
 |N_{Q_m}(P)|
 &=1+\binom r2+r(m-r)\notag\\
 &=rm-\binom{r+1}{2}+1.\label{eq:uppercount}
\end{align}
Recall $h=2^k$ and $b=h\left[r(n-k)-\binom{r+1}{2}+1\right]$ defined in Eq.~\eqref{eq:parameters}.
Consequently, $|F_1|=b$ and $|F_2|=b+h$.

Let $Z=V(Q_m)\setminus(P\cup N_{Q_m}(P))$.
This set is nonempty because $m\ge 3$, so every weight-three vector is in $Z$.
The residual graph $Q_n-F_1$ contains the $r$ isolated
subcubes $U_i$ and the nonempty graph $Q_k\mathbin\square Q_m[Z]$.
No connectedness claim about $Q_m[Z]$ is needed. Each of its
vertices lies in a full $Q_k$ subgraph, and its nonemptiness provides the
additional required component.
After deleting $U_1$ as well, $Q_n-F_2$ still has at least $r$ components.
Every surviving vertex in either residual graph has all its $k$
neighbors within its $Q_k$ subgraph. Hence, both fault sets satisfy the
conditions stated in Eq.~\eqref{eq:admissible}.
Moreover, $F_1$ is admissible for $r+1$ components.

Since there is no edge between $F_2\setminus F_1=U_1$ and
$V(Q_n)\setminus F_2$, the pair of $F_1$ and $F_2$ is therefore indistinguishable in
both models. Specifically, failure of diagnosability at $t=|F_2|=b+h$ gives the claimed
upper bound $D_{k,r}^{\mathcal M}(Q_n)\le b+h-1$, and the fault set $F_1$ disconnecting $U_1$ and $V(Q_n)\setminus F_2$ indicates that $\GCC_{k,r+1}(Q_n)\le |F|=b$.
\end{proof}

\section{Proof of the lower bound for diagnosability and connectivity}

In this section, we continue analyzing the lower bound on $D_{k,r}^{\mathcal M}(G)$ for $\mathcal M\in\{\PMC,\MM\}$. First, we show that the dimension threshold $n\ge\Nzero$ is sufficient. Recall Eqs.~\eqref{eq:parameters} and \eqref{eq:nzero} with $b$, $h$, $M$ and $\Nzero$.

Since $M=rh$ and $b=h\left[r(n-k)-\binom{r+1}{2}+1\right]$, an exact calculation using Eq.~\eqref{eq:phi} gives
\begin{equation*}\label{eq:thresholdidentity}
\begin{split}
 \phi_n(M+1)-b
&=\left[n(M+1)-{M+2 \choose 2}+1\right]-
	h\left[r(n-k)-\binom{r+1}{2}+1\right]\\
&=\left[nrh+n-\frac{1}{2}r^{2}h^{2}-\frac{3}{2}rh\right]-
	\left[nrh-hkr-\frac{1}{2}hr^{2}-\frac{1}{2}hr+h\right]\\
&=n-\frac{h}{2}\Bigl(r^{2}(h-1)+2r(1-k)+2\Bigr) \\
&=n-\Nzero.
\end{split}
\end{equation*}
Thus $n\ge\Nzero$ implies
\begin{equation}\label{eq:comparison}
 b-1\le\phi_n(M+1)-1
 =n(M+1)-\frac{M(M+3)}2-1.
\end{equation}
This is precisely the hypothesis of Lemma~\ref{lem:giant} with $q=M$ (see Eq.~\eqref{lem:giant}) and the premise of Lemma~\ref{lem:upper}. For clarity, all side conditions derive from the same threshold,
which we verify below.

Since $r\ge 2$ and $h-1=2^k-1\ge k+1$ for $k\ge2$,
\begin{align*}
 \Nzero-M
 &=\frac{h}{2}\Bigl(r^{2}(h-1)+2r(1-k)+2\Bigr)-rh\\
 &\ge\frac h2\Bigl(r^2(k+1)-2rk+2\Bigr)\\
 &\ge\frac h2\bigl[rk(r-2)+r^2+2\bigr]\ge3h\ge12.
\end{align*}
Since $M=rh=r2^k\geq \max\{r+k,8\}$, it follows that
$n\ge \Nzero\ge M+12\ge20$ and $M\le n-12<n-3$
(satisfying the hypothesis of Lemma~\ref{lem:giant}), implying
$n-k\ge (M+12)-k\ge r+12\ge \max\{r,3\}$ (satisfying the premise of Lemma~\ref{lem:upper}).

Suppose $C\subseteq V(Q_n)$ satisfies $0<|C|\le b-1$. By Eq.~\eqref{eq:comparison},
\[
|C|\le n(M+1)-\frac{M(M+3)}{2}-1.
\]
Thus, this bound on $|C|$ is equivalent to Eq.~\eqref{eq:giantthreshold}
in Lemma~\ref{lem:giant} with $q=M$.
Since $k \ge 2$ and $r \ge 2$, we have $-rkh \le -4h$ and $-h\binom{r+1}{2} \le -3h$.
Also, since $n \ge 20$, it follows that $rhn=Mn\le (n-12)n=n^2-12n<n^2$. Let $t=b-1+h$. Then
\[
\begin{split}
t &=(b-1)+h=rhn-rkh-h{r+1 \choose 2}+2h-1\\
&\le (n^2-12n)-4h-3h+2h-1<n^2-12n\\
&< n^2
\end{split}
\]
and
\[
|C|+M\le (b-1)+M=(t-h)+M<(n^2-h)+(n-12)=n^2+n.
\]
When $n\ge 20$, we can verify that $2^{n}\ge 3n^{2}+n$. By Eq.~\eqref{eq:giantsize} in Lemma~\ref{lem:giant}, $Q_n-C$ has a component $L$ with
\begin{equation}\label{eq:giantdominates}
 |V(L)|\ge 2^n-|C|-M>2^n-(n^2+n)\ge 2n^2>2t.
\end{equation}


We are now in a position to show that the lower bound $D_{k,r}^{\mathcal M}(G) \ge t=b-1+h$ holds.
Suppose, for contradiction, that two distinct admissible fault sets
$F_1,F_2$ satisfy $|F_i|\le t$ and are indistinguishable in one of the
models. Use the partition described in Eq.~\eqref{eq:partition}.
By Lemma~\ref{lem:models}, Eq.~\eqref{eq:noedges} holds, and each nonempty
set among $A, B, R$ induces a graph of minimum degree at least $k$.
Since $A\cup B\ne\varnothing$, Lemma~\ref{lem:minsize} shows that at
least one of $A$ and $B$ has size at least $h=2^k$. Consequently,
\begin{equation}\label{eq:Cbound}
 |C|=|F_1\cap F_2|\le t-h=b-1.
\end{equation}

Apply Lemma~\ref{lem:giant} to $C$ using Eq.~\eqref{eq:comparison}.
The residual graph $Q_n-C$ has a component $L$ with $|V(L)|\ge 2^n-|C|-M$,
and the number of vertices outside $L$ is at most $M=rh$.
Since $E(R,A\cup B)=\varnothing$,
$L$ is either entirely contained in $R$ or in $A\cup B$.
However, since $|A\cup B|\le|F_1|+|F_2|\le 2t$,
Eq.~\eqref{eq:giantdominates} implies that $V(L) \subseteq R$.

Let $c$ be the number of components of $Q_n[R]$ other than $L$, and let
$p=\comp(Q_n[A])$ and $q=\comp(Q_n[B])$, with the count set to zero if the set is empty.
Let $R_0$ denote the union of the $c$ small components of $R$.
Each component counted by $c$, $p$, and $q$ has at least $h$ vertices. Thus,
\begin{equation}\label{eq:budget}
 (c+p+q)h\le |R_0|+|A|+|B|\le rh.
\end{equation}
The two admissibility conditions imply
\begin{equation}\label{eq:componentcounts}
 \comp(Q_n-F_1)=c+q+1\ge r,\qquad  \comp(Q_n-F_2)=c+p+1\ge r,
\end{equation}
because the residual graphs are $Q_n[B\cup R]$ and $Q_n[A\cup R]$.

Two configurations of the fault sets are considered as follows:

\paragraph{Case 1. The fault sets are nested.}
Without loss of generality, assume $A=\varnothing$ and
$B\ne\varnothing$. Then $p=0$, $q\ge1$, and
Eq.~\eqref{eq:componentcounts} implies $c\ge r-1$.
Together with Eq.~\eqref{eq:budget}, this forces
\[
 c=r-1,\qquad q=1,\qquad |B|=h,
\]
and every component in $R_0$ also has exactly $h$ vertices. By
Lemma~\ref{lem:minsize}, each of these $r$ components is a $k$-subcube, and they
are pairwise nonadjacent.

\paragraph{Case 2. The fault sets are not nested.}
Here $p,q\ge1$. From \eqref{eq:componentcounts},
\[
 c\ge r-1-\min\{p,q\}.
\]
It follows that
\[
 c+p+q\ge r-1+\max\{p,q\}\ge r.
\]
Equality must hold throughout by \eqref{eq:budget}. Therefore
\[
 p=q=1,\qquad c=r-2,\qquad |A|=|B|=h,
\]
and every component of $R_0$ has exactly $h$ vertices.
Again the $r$ pieces are $k$-subcubes. No two components of $R_0$
are adjacent, and none is adjacent to $A$ or $B$. The only possible
adjacent pair is $A, B$ themselves.

In both cases, set $W=A\cup B\cup R_0$. The set $W$ is a union of
exactly $r$ disjoint $k$-subcubes satisfying Lemma~\ref{lem:cubefamily}.
Since $W$ is a union of components of $Q_n-C$, $N(W)\subseteq C$.
Consequently,
\[
 |C|\ge|N(W)|\ge b,
\]
which contradicts Eq.~\eqref{eq:Cbound}. Thus, every admissible pair of size at most
$t$ is distinguishable under both models. Combining this
lower bound with Lemma~\ref{lem:upper} proves Eq.~\eqref{eq:main}.

It remains to prove the equality in Eq.~\eqref{eq:connectivity} for the connectivity $\GCC_{k,r+1}(Q_n)$. Lemma~\ref{lem:upper} gives $\GCC_{k,r+1}(Q_n)\le b$.
For the reverse inequality, suppose that $F$ is a $k$-good-neighbor
$(r+1)$-component cut with $|F|\le b-1$.
By Eq.~\eqref{eq:comparison} and Lemma~\ref{lem:giant} with $S=F$ and $q=M$,
$Q_n-F$ has a component $L$. At most $rh$ surviving
vertices lie outside $L$. Since $F$ is a $k$-good-neighbor
$(r+1)$-component cut, $Q_n-F$ has at least $r$ components other than $L$,
each with at least $h$ vertices by Lemma~\ref{lem:minsize}.
Hence, there are exactly $r$ small components, each a $k$-subcube.
Let $W$ be their union. These components are pairwise nonadjacent, and $N(W)\subseteq F$.
Lemma~\ref{lem:cubefamily} yields $|F|\ge|N(W)|\ge b$, a contradiction.
This proves Eq.~\eqref{eq:connectivity} and completes the proof of
Theorem~\ref{thm:main}.

\section{Concluding remarks}

Theorem~\ref{thm:main} determines an exact value for every pair of integers $k,r\ge2$ once the declared dimension condition is satisfied. Thus, both parameters can be arbitrarily large and need not be restricted to a finite range. For fixed $k,r$, the result applies to all sufficiently large $n$. From Theorem~\ref{thm:main},
substituting the indicated parameter into Eqs.~\eqref{eq:main}, \eqref{eq:connectivity} and \eqref{eq:nzero}, we immediately obtain the following results.

\begin{corollary}\label{cor:Diagnosability}
The following identities hold for $r\ge 2$ in both the PMC and MM$^*$ models:
\begin{align*}
 D_{2,r}^{\mathcal M}(Q_n)&=4rn-2r^2-10r+7,
 & \text{if}\ n&\ge6r^2-4r+4,\quad r\ge2;\\
 D_{3,r}^{\mathcal M}(Q_n)&=8rn-4r^2-28r+15,
 & \text{if}\ n&\ge28r^2-16r+8,\quad r\ge2;\\
 D_{4,r}^{\mathcal M}(Q_n)&=16rn-8r^2-72r+31,
 & \text{if}\ n&\ge120r^2-48r+16,\quad r\ge2.
\end{align*}
For arbitrary $k\ge2$,
$D_{k,2}^{\mathcal M}(Q_n)=2^k(2n-2k-1)-1$
if $n\ge2^k(2^{k+1}-2k+1)$.
\end{corollary}

\begin{corollary}\label{cor:Connectivity}
The following identities hold for $r\ge 2$ in both the PMC and MM$^*$ models:
\begin{align*}
 \GCC_{2,r+1}(Q_n)&=(4n-10)r-2r^2+4,
 & \text{if}\ n&\ge6r^2-4r+4,\quad r\ge2;\\
 \GCC_{3,r+1}(Q_n)&=(8n-28)r-4r^2+8,
 & \text{if}\ n&\ge28r^2-16r+8,\quad r\ge2;\\
 \GCC_{4,r+1}(Q_n)&=(16n-72)r-8r^2+16,
 & \text{if}\ n&\ge120r^2-48r+16,\quad r\ge2.
\end{align*}
For arbitrary $k\ge2$,
$\GCC_{k,3}(Q_n)=2^{k+1}(n-k-1)$
if $n\ge2^k(2^{k+1}-2k+1)$.
\end{corollary}

Note that for $k=r=2$, the applicable dimension for $D_{2,2}^{\mathcal M}(Q_n)=8n-21$ has been improved from $n \ge 24$ (a result of~\cite{Mao2026}) to $n \ge 20$. The improvement comes from applying Lemma~\ref{lem:giant} to the common fault set
$C=F_1\cap F_2$, whose size is at most $t-2^k$ (see Eq.~\eqref{eq:Cbound}), rather than applying it first to an entire fault set of size at most $t$.

For potentially smaller feasible dimensions, the results neither assert that Eqs.~\eqref{eq:main} and \eqref{eq:connectivity} hold nor confirm that they do not. This threshold follows from a general large-component estimate and is a sufficient consequence of that estimate. It is possible to refine the lower bound on feasible dimensions, and improving it would involve a distinct and independent extremal problem. For instance, Corollary~\ref{cor:Connectivity} indicates that $GCC_{2,3}(Q_n)=8n-24$ for $n\ge 20$, while Zhu et al.~\cite{Zhu2022} tackle this specific case for $n\ge 11$.

In addition, we do not apply Theorem~\ref{thm:main} for $k=0$ or $k=1$, since Lemma~\ref{lem:models} does not apply in these cases. The upper bound in Lemma~\ref{lem:upper} remains valid over its much wider stated range.

%

\section*{Declaration of competing interest}

The authors declare that they have no known competing financial interests or personal rela-
tionships that could have appeared to influence the work reported in this paper.

\section*{Data availability}

No data was used for the research described in the article.

\end{document}